%% file: main.tex
\documentclass[journal=jpclcd,manuscript=letter]{achemso}

\usepackage{graphicx}
\usepackage{url}
\usepackage{booktabs}
\usepackage{adjustbox}
\usepackage[T1]{fontenc}
\usepackage{xcolor}
\usepackage[version=4]{mhchem}
\newenvironment{ruledtabular}{\par\centering\let\hline\midrule}{\par}

\input{tables/sciglass_stats.tex}

\author{Jaehyung Lee}
\affiliation{Department of Materials Science and Engineering, Whiting
School of Engineering, The Johns Hopkins University, Baltimore, MD 21218,
USA}
\author{Kent Zhang}
\affiliation{Department of Electrical and Computer Engineering, Whiting
School of Engineering, The Johns Hopkins University, Baltimore, MD 21218,
USA}
\author{Kamal Choudhary}
\email{kchoudh2@jhu.edu}
\affiliation{Department of Materials Science and Engineering, Whiting
School of Engineering, The Johns Hopkins University, Baltimore, MD 21218,
USA}
\alsoaffiliation{Department of Electrical and Computer Engineering,
Whiting School of Engineering, The Johns Hopkins University, Baltimore, MD
21218, USA}

\title{AmorphousMat: A Large-Scale Amorphous Materials Database with
Crystal-to-Glass Generative Modeling}

\begin{tocentry}
\noindent\includegraphics[width=2in]{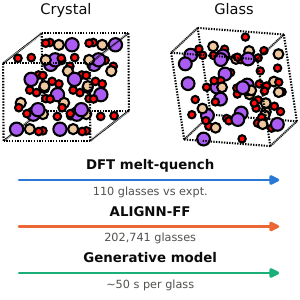}
\end{tocentry}
\makeatletter
\renewcommand*{\acs@abstract@extras}{\acs@keywords@print}

\let\acs@savednewpage\newpage
\g@addto@macro\acs@maketitle@extras{\global\let\newpage\relax}
\makeatother

\begin{document}
\makeatletter\global\let\newpage\acs@savednewpage\makeatother

\begin{abstract}
Amorphous materials are central to optical, electronic and energy
technologies, yet computational materials databases remain almost entirely
crystalline, because amorphous solids are hard to generate at scale. Here we introduce AmorphousMat, 202,741 amorphous
structures made from JARVIS-DFT and Alexandria database with one
melt-quench protocol and the ALIGNN-FF universal force field. Against
\sgN{} experimental results, DFT melt-quench densities have a mean absolute
error (MAE) of 0.21~g\,cm$^{-3}$. ALIGNN-FF reproduces the DFT local structure and
MAE, and is the most accurate of 21 universal force fields run through
the same protocol. AmorphousMat enables generative modeling from composition alone: a
graph-based diffusion model, ALIGNN-Inverse, generates a glass in about 50~s and reproduces held-out ALIGNN-FF melt-quench structures. Code and data are available
at \url{https://github.com/atomgptlab/amorphousmat} and a web application
at \url{https://atomgpt.org/amorphous}.
\end{abstract}

Amorphous solids are everywhere in technology: oxide glasses in optical
fibres and displays, amorphous oxide semiconductors in thin-film
transistors~\cite{nomura2004igzo}, chalcogenide glasses in phase-change
memory~\cite{wuttig2007pcm}, amorphous high-$\kappa$ oxides such as
\ce{HfO2} and \ce{Al2O3} as gate dielectrics~\cite{wilk2001highk,robertson2005highk},
and amorphous coatings and solid electrolytes in devices. The large computational databases that now
guide materials discovery, such as the Materials Project, OQMD, JARVIS-DFT
and
Alexandria~\cite{jain2013mp,saal2013oqmd,choudhary2020jarvis,choudhary2025jarvisinfra,garrity2021wannier,schmidt2023alexandria},
are nevertheless built almost entirely from crystals, because an amorphous
solid has no unit cell~\cite{zachariasen1932}: its structure is an ensemble
that depends on how it was made~\cite{drabold2009amorphous,madanchi2025amorphous}.

The standard route to an amorphous model is to melt a structure and quench
it with molecular dynamics. Ab initio molecular dynamics (AIMD) gives the
most transferable bonding but limits simulations to about a hundred atoms
and cooling rates of $10^{14}$ to $10^{15}$~K/s, and properties such as the
density depend on that rate~\cite{PhysRevB.54.15808,10.1098/rsta.2022.0251}.
Statistical alternatives, such as bond-switching continuous random
networks or relaxed random molecular arrangements, avoid the quench but
are tailored to particular network types~\cite{barkema2000crn,worden2026random}.
AIMD glasses have nonetheless proved useful at
scale~\cite{aykol2018amorphous}, and the largest ab initio set holds about
5000 structures~\cite{mpamorph}. Machine-learned potentials fitted to
one system give realistic amorphous carbon, Si, \ce{TiO2}, \ce{HfO2} and
\ce{Al2O3}~\cite{deringer2017carbon,deringer2018asi,mavracic2018tio2,sivaraman2020hfo2,harper2024alumina},
but each needs its own training data. Universal machine-learned force
fields~\cite{chen2022m3gnet,choudhary2023alignnff,deng2023chgnet} make
database-scale melt-quench simulations affordable,
but they transfer poorly to the amorphous
state~\cite{fragapane2026amorphousmaterialsfrontierchallenge}, and the
density is a particular weakness: universal potentials gave amorphous
\ce{IrO2} densities of 1 to 4~g\,cm$^{-3}$ against 10.0~g\,cm$^{-3}$ from
AIMD~\cite{li2026meltquench}, and a PBE-trained potential underestimated
aluminosilicate densities by about 10\%~\cite{jung2025metallosilicate},
consistent with the missing dispersion interactions identified for
silicate-glass potentials~\cite{pedone2025dispersion}.
Benchmarks of universal force fields such as Matbench
Discovery~\cite{riebesell2025matbench} and CHIPS-FF~\cite{wines2025chipsff}
test crystal stability and properties such as elastic constants, phonons,
defects and surfaces, but not amorphous structure; we will add the AmorphousMat
glass-density benchmark to CHIPS-FF.
Generative models now produce crystals in seconds, by
diffusion~\cite{xie2022cdvae,jiao2023diffcsp,zeni2025mattergen} or with
fine-tuned language
models~\cite{gruver2024llmcrystal,antunes2024crystallm,choudhary2024atomgpt},
which also determine structures from diffraction patterns and microscopy
images~\cite{choudhary2025diffractgpt,choudhary2025microscopygpt} and,
combined with graph networks, predict their
properties~\cite{li2025hybridllmgnn},
but they have been trained only on ordered structures, because no large
set of amorphous structures existed.

\begin{figure}[!htbp]
\includegraphics[width=\textwidth]{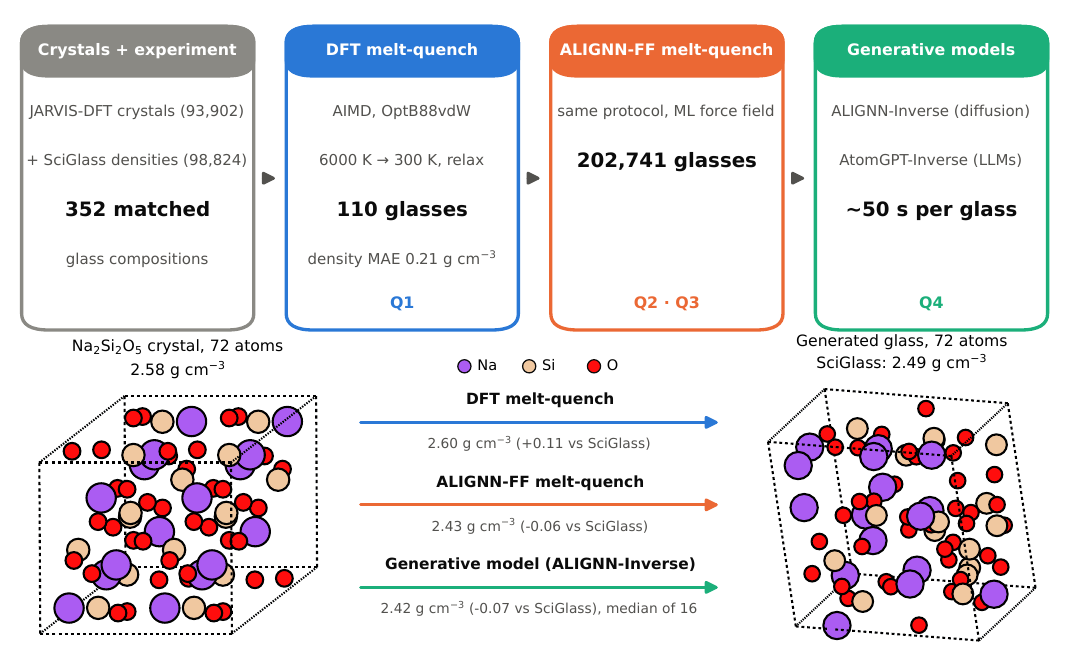}
\caption{\label{fig:workflow}Workflow and the four questions (Q1 to Q4). Bottom: \ce{Na2Si2O5}
(JVASP-97820) by the three routes, with
densities and deviations from SciGlass (2.49~g\,cm$^{-3}$); generative
value: median of 16 samples.}
\end{figure}

Here we ask four questions (Figure~\ref{fig:workflow}). (Q1) Does a
uniform ab initio melt-quench reproduce measured glass densities across
many chemistries? (Q2) Can a universal force field replace DFT in the same
protocol? (Q3) Can it build a large, consistent amorphous database? (Q4)
Can a generative model trained on that database replace the molecular
dynamics, and does it matter whether it is a diffusion model or a language
model? We answer them with DFT glasses benchmarked against the SciGlass
database~\cite{sciglass}, ALIGNN-FF~\cite{choudhary2021alignn,choudhary2023alignnff}
glasses compared with both DFT and experiment, the AmorphousMat database, and
two generative-model families trained on it: ALIGNN-Inverse, a graph-network
diffusion model, and AtomGPT-Inverse, fine-tuned language models.

We first ask whether an ab initio melt-quench gives the measured glass
density (Q1). SciGlass compositions were matched to JARVIS-DFT crystals with the same
reduced formula (352 compositions). Each crystal was repeated to about
9~\AA{} per side (60 to 160 atoms), melted and quenched at fixed volume from
6000 to 300~K in 5~ps with OptB88vdW~\cite{klimes2010optb88,klimes2011vdw},
and relaxed in shape, volume and positions (Methods). The benchmark uses
compositions with at least two density measurements and no magnetic
transition metals; the \sgN{} glasses finished so far contain one to four
elements and cover silicates, borates, phosphates, other oxides and
chalcogenides (Tables~S1 and S4).

Before the benchmark we tested the protocol on seven systems with
established amorphous models (Table~S3). Amorphous Si comes out at
2.24~g\,cm$^{-3}$ against 2.29~g\,cm$^{-3}$ measured and SiC within its
film range, whereas \ce{SiO2} (2.47 against 2.20~g\,cm$^{-3}$) and
\ce{B2O3} (2.23 against 1.83~g\,cm$^{-3}$) are too dense; both start from
crystals much denser than the glass. An added constant-pressure stage at
300~K changes the relaxed densities by at most 0.05~g\,cm$^{-3}$, and an
anneal leaves \ce{SiO2} unchanged and lowers \ce{B2O3} only to
2.12~g\,cm$^{-3}$, so we kept the simpler two-step protocol.

\begin{figure}[!htbp]
\includegraphics[width=\textwidth]{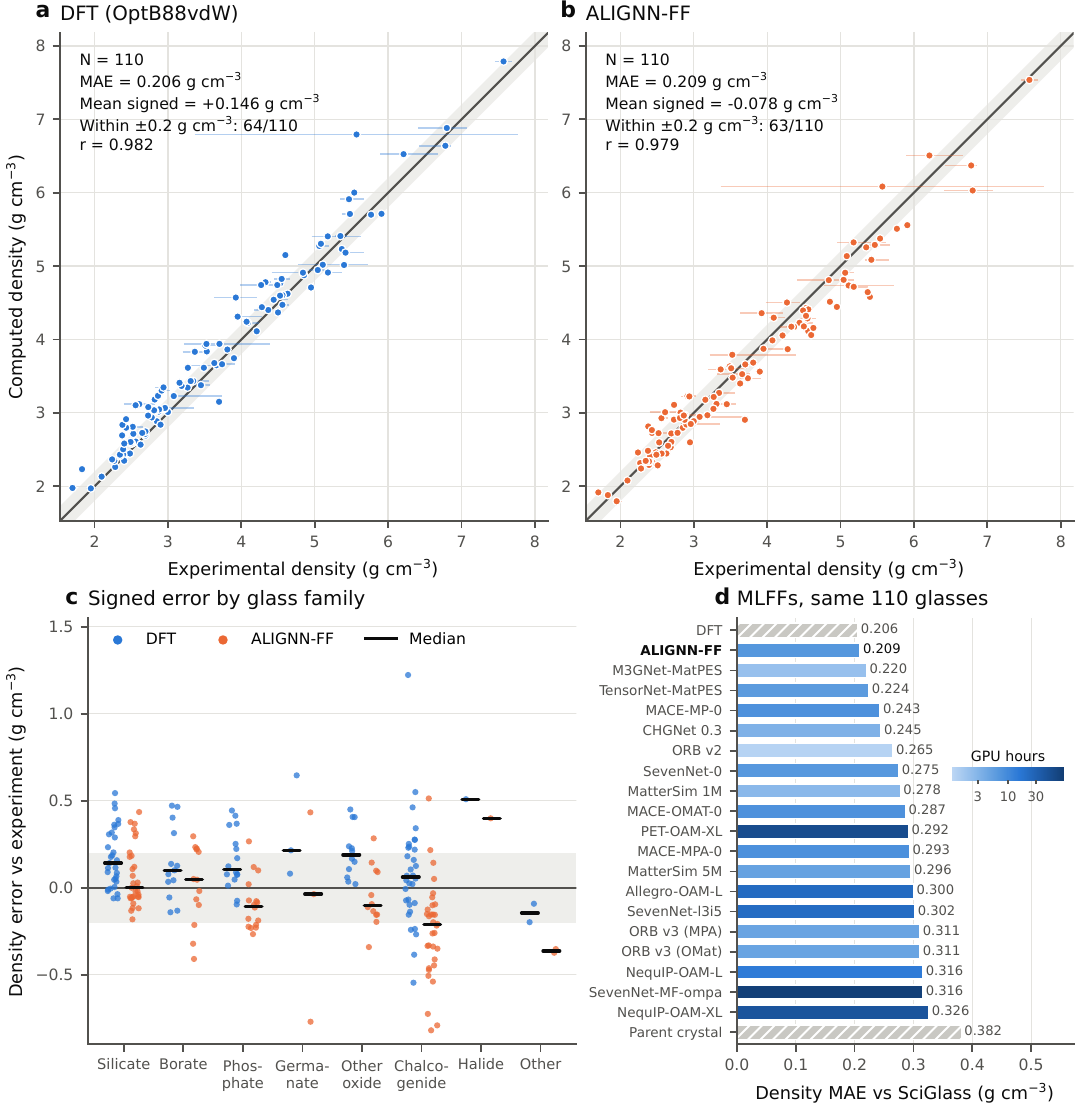}
\caption{\label{fig:parity}Glass density against SciGlass for the \sgN{} benchmark glasses:
(a) DFT, (b) ALIGNN-FF, (c) signed error by family, (d) density MAE of
universal force fields with the same protocol, coloured by GPU hours;
band: $\pm$0.2~g\,cm$^{-3}$.}
\end{figure}

The DFT densities follow experiment closely
(Figure~\ref{fig:parity}a): the mean absolute error (MAE) is 0.21~g\,cm$^{-3}$,
the median absolute error 0.15~g\,cm$^{-3}$, and 64 of \sgN{} glasses lie
within $\pm$0.2~g\,cm$^{-3}$ ($r=0.98$). Simple baselines do much worse
(Table~S2): the crystal density gives 0.38~g\,cm$^{-3}$, and even the
crystal density scaled by the factor that best fits these experiments
gives 0.26~g\,cm$^{-3}$, so the melt-quench adds information that the
crystal does not carry. The errors are systematic. \sgNOver{} of \sgN{}
glasses come out too dense (mean signed error +0.15~g\,cm$^{-3}$), with a
positive median in nearly every family (Figure~\ref{fig:parity}c), part of which
is expected from relaxing at 0~K. The largest errors follow the starting
crystal: the error grows with how much denser the crystal is than the
glass ($r=0.79$), and the 11 glasses whose crystals are more than 25\%
denser have a median error of +0.39~g\,cm$^{-3}$, against +0.09~g\,cm$^{-3}$
for the other 99. \ce{B2O3}, \ce{Na2Si3O7} and TlS (+0.40, +0.48 and
+1.22~g\,cm$^{-3}$) start from crystals 0.72, 0.81 and 2.12~g\,cm$^{-3}$
denser than the glass, and the quench lowers their density by only 0.32,
0.32 and 0.90~g\,cm$^{-3}$. A 5~ps fixed-volume quench cannot open a dense network, and an
added constant-pressure anneal does not either (Table~S3). The reference
data matter as well: for 45 further glasses with a single SciGlass
measurement, the median absolute error rises to 0.26~g\,cm$^{-3}$.
Two caveats apply to the benchmark: \sgNCapped{} of the \sgN{}
relaxations stopped at the 300-step limit, and two of the larger errors,
\ce{B2O3} and \ce{As2Se3} (+0.40 and +0.55~g\,cm$^{-3}$), occur in the
smallest, 60-atom cells, so finite-size effects cannot be ruled out.

Next we ask whether a force field can replace DFT in the same protocol
(Q2). We ran ALIGNN-FF with the same starting cells and temperature
schedule. On the reproduction set, models trained on MPtrj, MatPES-PBE and
MatPES-r$^2$SCAN~\cite{deng2023chgnet,kaplan2025matpes} reproduce the DFT
densities within 0.07 to 0.11~g\,cm$^{-3}$ and the mean coordination numbers within
0.07 to 0.13, comparable with the seed-to-seed scatter of
0.05 to 0.07~g\,cm$^{-3}$ (Table~S5); MatPES-PBE gives the smallest
differences, so we used it throughout. For the structure, the
partial pair distribution functions of the DFT and ALIGNN-FF glasses nearly
coincide in the positions and widths of the first two shells
(Figure~S1). Over 128 glasses computed with both methods, the mean
absolute difference in coordination number is 0.21, and the median $R$
factor between the total $g(r)$ curves is 0.14, against 0.46 between the
starting crystal and the DFT glass, so the force field reproduces the
amorphous structure rather than remembering the crystal. The largest
differences, about one neighbour, are for large modifier cations such as La
and Ba, which ALIGNN-FF undercoordinates, and for As in As-rich
chalcogenides.

The densities differ more than the structures. On the \sgN{} benchmark
glasses, ALIGNN-FF glasses are a median 0.18~g\,cm$^{-3}$ lighter than the
DFT glasses, most for chalcogenides ($-$0.26), other oxides ($-$0.26) and
phosphates ($-$0.24~g\,cm$^{-3}$) and least for silicates and borates
($-$0.11 and $-$0.14~g\,cm$^{-3}$). This pattern is consistent with the reference functionals:
MatPES-PBE has no dispersion correction, whereas OptB88vdW includes van
der Waals binding~\cite{pedone2025dispersion}, which matters most in the
soft chalcogenide networks.
Because DFT overestimates and ALIGNN-FF underestimates the density, the two
reach almost the same error against experiment (Figure~\ref{fig:parity}a,b;
0.206 and 0.209~g\,cm$^{-3}$), with opposite signs (mean signed errors
+0.15 and $-$0.08~g\,cm$^{-3}$). The agreement of ALIGNN-FF with experiment is
therefore partly a cancellation of errors, and structure and density have
to be validated separately. Over all 352 matched compositions, including
those without a DFT glass, ALIGNN-FF gives an MAE of 0.33~g\,cm$^{-3}$
with almost no bias ($-$0.06~g\,cm$^{-3}$). The error is
0.24~g\,cm$^{-3}$ for the 220 compositions with at least two measurements
and 0.47~g\,cm$^{-3}$ for the 132 with only one, so the quality of the
reference data matters as much as the model.

To place ALIGNN-FF among current universal force fields, we ran 18 others,
most of them from Matbench Discovery~\cite{riebesell2025matbench} and listed with their
checkpoints in Table~S7~\cite{batatia2025macemp0,neumann2024orb,rhodes2025orbv3,park2024sevennet,yang2024mattersim,musaelian2023allegro,batzner2022nequip,tan2026nequip,simeon2023tensornet,barrosoluque2024omat24,pozdnyakov2023pet,mazitov2025petmad,kim2025sevennetmf}, through the same
protocol on the same \sgN{} glasses (Figure~\ref{fig:parity}d; GPU hours
are per-glass wall times divided by the number of glasses sharing the GPU,
and DFT and the parent crystal, which have no force-field cost, are hatched). Their
density MAEs range from 0.220 to 0.326~g\,cm$^{-3}$ at 1.2 to 82 GPU hours
for the whole set, against 0.209~g\,cm$^{-3}$ and 7.0 GPU hours for
ALIGNN-FF, and all of them do better than the parent crystal
(0.382~g\,cm$^{-3}$). Larger models trained on larger data sets are not
more accurate here: the models trained on MatPES-PBE (M3GNet, TensorNet)
come closest to DFT, while those trained on OMat24 or OAM data have MAEs
of at least 0.269~g\,cm$^{-3}$, and the larger variant of a model family (NequIP-OAM-XL, SevenNet-l3i5) is never better than the smaller one. The OAM models include GRACE-1L-OAM (0.269~g\,cm$^{-3}$) and GRACE-2L-OAM (0.298~g\,cm$^{-3}$)~\cite{bochkarev2024grace}, which ran on CPUs and are not shown in Figure~\ref{fig:parity}d.

\begin{figure}[!htbp]
\includegraphics[width=\textwidth]{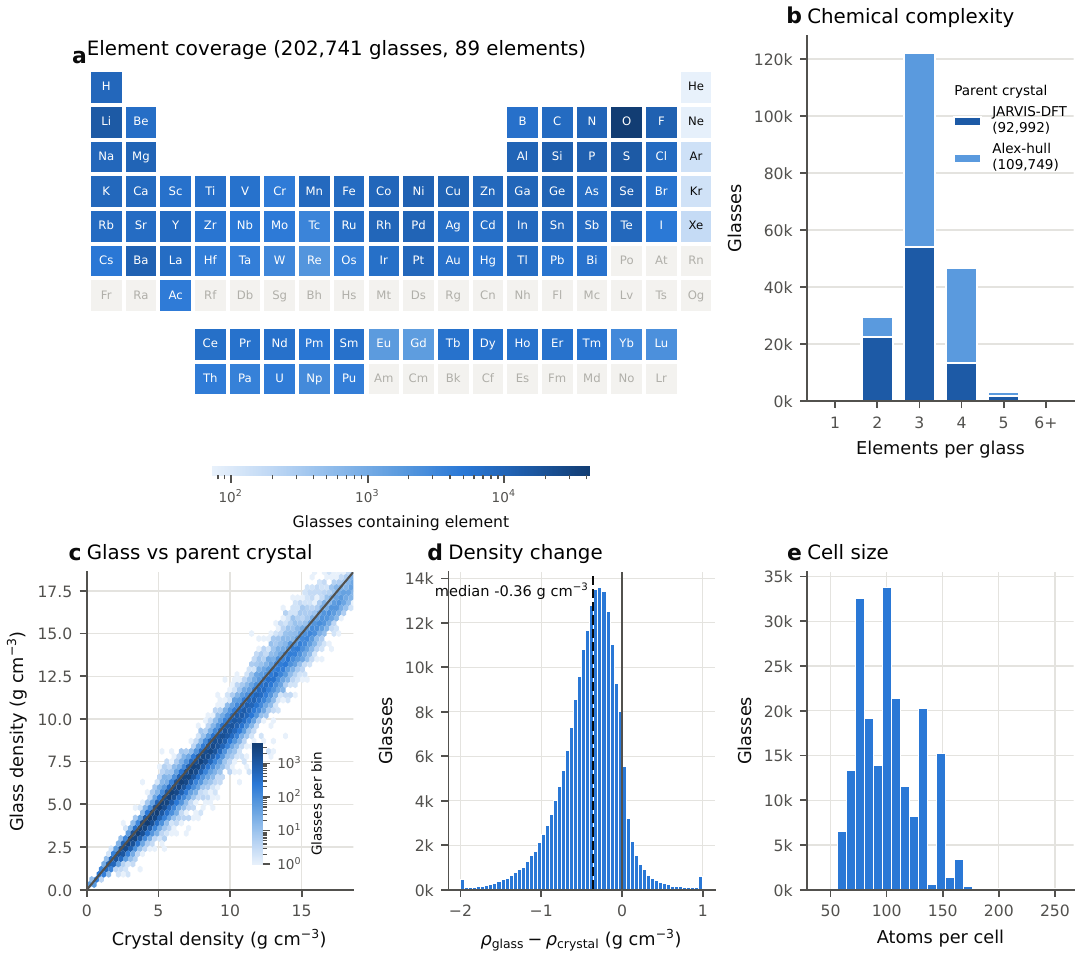}
\caption{\label{fig:database}The AmorphousMat database (202,741 glasses from JARVIS-DFT and
Alex-hull crystals): (a) element counts, (b) elements per glass,
(c) glass vs crystal density, (d) density change on amorphization,
(e) atoms per cell.}
\end{figure}

With the protocol validated, we used ALIGNN-FF to build the database
(Q3), applying it to JARVIS-DFT crystals
and to the stable crystals on the Alexandria convex hull (Alex-hull), of
up to 400 atoms. AmorphousMat contains 202,741 glasses, 92,992 from JARVIS-DFT
and 109,749 from Alex-hull, with
89 elements; oxygen is the most common (41,923 glasses), 60\% are ternary
and 25\% have four or more elements, and the median cell has 96 atoms
(Figure~\ref{fig:database}). Amorphization lowers the density in 91\% of
the cases (median $-$0.36~g\,cm$^{-3}$), the usual sign for real glasses; the
remaining 9\% are kept in the database and should be screened before use. A glass costs a median of 36~min on a GPU shared by up to 18 runs. Every glass was made with one model and one protocol, but the database extends beyond what we validated,
for example to 10,958 glasses containing Ni. We therefore see it as a
large, uniform set of starting structures and training data rather than as
converged glass structures for each composition.

Finally, we ask whether a generative model can replace the molecular
dynamics (Q4). We trained two kinds of generative model on the same ALIGNN-FF glasses
(at most 80 atoms, so their use for the larger database cells is untested), split by reduced formula into 13,058 training, 736
validation and 704 test glasses (557 compositions) so that no test
composition is seen in training. ALIGNN-Inverse, the inverse-design module
of ALIGNN~2.0~\cite{lee2026alignn2}, is a score-based diffusion
model~\cite{song2021sde} whose denoiser is an ALIGNN network on
interatomic distances and bond angles (3.8 million parameters),
conditioned on the composition and, optionally, the density. The
AtomGPT-Inverse models are language models fine-tuned with low-rank
adapters~\cite{hu2022lora}, following AtomGPT~\cite{choudhary2024atomgpt},
to write the lattice and fractional coordinates as text: AtomGPT-Inverse
(Qwen3-4B~\cite{qwen3}) is given the formula and density, and AtomGPT-Inverse-X
(Qwen3-4B or Mistral-7B~\cite{jiang2023mistral}) the parent crystal.

\begin{figure}[!htbp]
\includegraphics[width=\textwidth]{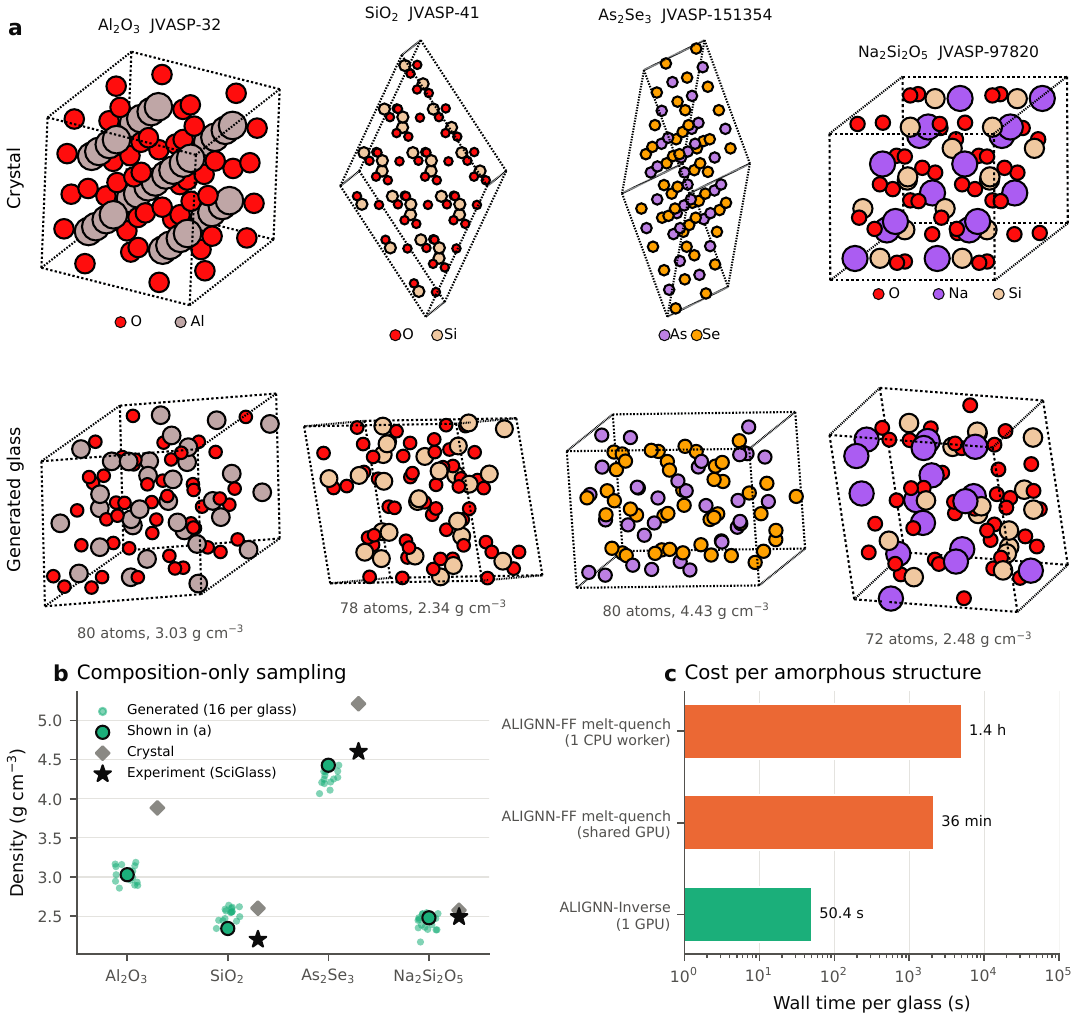}
\caption{\label{fig:showcase}ALIGNN-Inverse glasses from composition alone (only \ce{As2Se3} is
absent from the training set). (a) Crystal and generated glass (sample closest to
experiment), (b) densities of 16 samples, crystal and SciGlass, (c) wall
time per glass.}
\end{figure}

In practice the glass density is unknown, so the main use is to start
from a crystal and give only its composition (Figure~\ref{fig:showcase}).
For four JARVIS crystals, \ce{Al2O3}, \ce{SiO2}, \ce{As2Se3} and
\ce{Na2Si2O5} (glasses of the same composition from other parent crystals are in
the training set for all but \ce{As2Se3}), we sampled 16
glasses each. The median generated densities are 3.05~g\,cm$^{-3}$ for
\ce{Al2O3} (crystal 3.88), 2.55 for \ce{SiO2} (experiment 2.20), 4.26 for
\ce{As2Se3} (4.60) and 2.42 for \ce{Na2Si2O5} (2.49). The errors follow
those of the training data: the overestimate for \ce{SiO2} (+0.35~g\,cm$^{-3}$) is close to the DFT
and ALIGNN-FF melt-quench results (+0.27 and +0.24~g\,cm$^{-3}$), and the
underestimate for \ce{As2Se3} ($-$0.34~g\,cm$^{-3}$) follows ALIGNN-FF for
this glass ($-$0.54~g\,cm$^{-3}$). One of the 64
samples failed outright. A glass takes about 50~s on one GPU, roughly 40
times faster than an ALIGNN-FF melt-quench on a shared GPU and 110 times
faster than on one CPU worker (Figure~\ref{fig:showcase}c).

On the 704 held-out test glasses, conditioned on the reference density,
ALIGNN-Inverse reaches that density with a median absolute error of
0.15~g\,cm$^{-3}$ and
reproduces the reference pair distribution functions with a median cosine
similarity of 0.95, against 0.63 for a randomly chosen other test glass
and 0.53 for random positions in the correct cell (Figure~S2). The ccRMSD
of AtomBench~\cite{campbell2026atombench}, based on average minimum
distances~\cite{widdowson2022amd} and blind to atom types, gives the same
picture: 0.33~\AA{} for ALIGNN-Inverse against 2.41~\AA{} for a random
other glass and 1.04~\AA{} for random positions. Mean coordination numbers
agree to 0.46. The most stringent test is the energy. As generated, the
glasses lie a median 17~meV/atom above the relaxed melt-quench glass in
ALIGNN-FF energy; after at most 300 FIRE steps the median difference is
$-$4~meV/atom and 85\% lie within $\pm$50~meV/atom, so the generated
structures are about as relaxed as a $10^{15}$~K/s quench in the same
force field.

The language models, trained on exactly the same glasses, behave very
differently (Figure~S2b, Table~S6). More than 99\% of their outputs can be
parsed, and they learn something about density, but only 40 to 65\% have
the requested composition, 14 to 42\% contain atoms closer than 1~\AA, and
their ccRMSD of 1.25 to 1.53~\AA{} is no better than random positions in the
correct cell. The coordinates show why: in 95 to 96\% of their structures
more than half of the fractional coordinates lie on multiples of 1/24,
against 0.9\% of the reference glasses and none of the ALIGNN-Inverse
glasses. The models place atoms on a coarse grid rather than in a
continuous disordered network, and a larger base model (Mistral-7B) helps
only slightly. Nor do they copy the parent crystal: the pair distribution
functions of their outputs resemble the crystal supercell even less
(cosine similarity 0.07 to 0.12) than the reference glasses do (0.42). Their
densities are also less accurate; given the same target density,
AtomGPT-Inverse misses it by a median 0.44~g\,cm$^{-3}$, against
0.15~g\,cm$^{-3}$ for ALIGNN-Inverse. A plausible reason is the representation: a diffusion model
denoises continuous coordinates with a network built on distances and
angles, so disorder is as easy to express as order, whereas a language
model emits coordinates as tokens, with a loss that does not encode that
nearby numbers are close. Longer training, sampling at finite temperature
or coordinate-aware tokenization might narrow the gap, but on the evidence
here a geometric generative model is the better choice for amorphous
materials.

In summary, a uniform ab initio melt-quench reproduces glass densities to
0.21~g\,cm$^{-3}$ (MAE) across \sgN{} glasses, with errors that are largest where the parent
crystal is much denser than the glass. ALIGNN-FF reproduces the DFT
structures, and its agreement with experiment is partly a cancellation of
errors. AmorphousMat provides 202,741 uniformly made amorphous structures,
and ALIGNN-Inverse, trained on them, generates glasses close to ALIGNN-FF melt-quench glasses in
under a minute, whereas fine-tuned language models do not. The main
limitations are a single structure per composition, a quench rate of
$10^{15}$~K/s, \sgNCapped{} of \sgN{} DFT relaxations stopping at the step
limit, and generative models validated against ALIGNN-FF glasses rather
than experiment. Longer constant-pressure quenches in larger cells with
machine-learned potentials, which AmorphousMat, ALIGNN-Inverse and GPU-scaled
ALIGNN-FF~\cite{lee2026billion} make affordable, are
the natural next step, as is the glass transition temperature, which
SciGlass reports for 91 of the benchmark glasses.

\section{Methods}
DFT calculations used VASP~\cite{kresse1996vasp} with PAW
potentials~\cite{kresse1999paw}, OptB88vdW and the JARVIS-DFT cutoffs and
POTCARs. Melt-quench: fixed volume at the crystal density, Nos\'e
thermostat~\cite{nose1984}, $\Gamma$ point, linear cooling from 6000 to
300~K over 2500 steps of 2~fs. Relaxation: cell shape, volume and
positions, cutoff 1.3 times the largest ENMAX, forces below
0.01~eV\,\AA$^{-1}$, at most 300 ionic steps. The $\Gamma$ point alone is the
usual choice for molecular dynamics of disordered cells of this size (60 to
160 atoms in the benchmark). One structure per
composition. Force-field runs used ASE~\cite{larsen2017ase}, the same
starting cells and schedule (Berendsen NVT~\cite{berendsen1984}, 20~fs
time constant), then FIRE~\cite{bitzek2006fire} with a variable cell to
0.05~eV\,\AA$^{-1}$ (at most 1000 steps), single precision, one seed (the
looser threshold than for DFT suits single-precision force-field forces and
is one possible source of DFT/force-field differences); all
universal force fields used their released checkpoints and ASE
calculators. For the structure analysis, neighbours are atoms closer than
1.25 times the sum of covalent radii (cation-anion pairs only when both
are present); the same automatic definition is applied to every method, so
it suits comparisons between methods better than absolute coordination
numbers, and it is least suited to metallic glasses; $R=[\sum(g_1-g_2)^2/\sum g_1^2]^{1/2}$ for $r>1$~\AA.
ALIGNN-Inverse diffuses the lattice (log-symmetric
matrix) and fractional coordinates (wrapped normal, $\sigma$ 0.005 to 0.5)
over 1000 steps with atom types fixed; 3 ALIGNN and 3 graph-convolution
layers, 256 features; condition dropout 15\% and 10\% for
classifier-free guidance~\cite{ho2022cfg} (scale 2.0); 200-epoch run, checkpoint from epoch 127. The
language models used LoRA rank 16, one epoch, 4096 tokens and greedy
decoding. Full details are given in the Supporting Information.

\begin{suppinfo}
Selection of SciGlass compositions; DFT and ALIGNN-FF densities for all
\sgN{} benchmark glasses; baselines; reproduction set with NPT tests;
ALIGNN-FF models against DFT; local structure of DFT and ALIGNN-FF glasses
(Figure~S1); generative models on the held-out test glasses
(Figure~S2); generative-model metrics; force-field checkpoints and
training data (Table~S7); software versions (Table~S8); extended
methods (PDF).
\end{suppinfo}

\section{Data Availability}
The 202,741 AmorphousMat glass structures are available on Figshare at
\url{https://doi.org/10.6084/m9.figshare.35510878}. The benchmark glass
structures, input templates, density tables and the scripts that produce
every figure and table are available at
\url{https://github.com/atomgptlab/amorphousmat}. An interactive AmorphousMat web
app is available at \url{https://atomgpt.org/amorphous}.
The structures and models will also be accessible through the JARVIS
infrastructure~\cite{choudhary2025jarvisinfra} and the AtomGPT.org agentic
platform~\cite{lee2026agapi}. The density comparisons use SciGlass data
(\copyright{} EPAM Systems, made available under the Open Database License,
ODbL v1.0~\cite{sciglass}); the derived SciGlass density tables released
with this Letter are likewise made available under the ODbL v1.0.
The trained ALIGNN-Inverse model (checkpoint, configuration and
train/validation/test split) is available on Figshare at
\url{https://doi.org/10.6084/m9.figshare.35492209}.

\section{Notes}
The authors declare no competing financial interest.

\begin{acknowledgement}
This work was supported by the National Science Foundation under Award
No.~2607469 and the U.S. Department of Energy under Award
No.~DE-SC0026725. During the preparation of this work, the authors used
large language models (LLMs) to assist with drafting and editing portions
of this manuscript. After using these tools, the authors reviewed and
edited the content as needed and take full responsibility for the content
of the published article.
\end{acknowledgement}

\nocite{choudhary2020jarvis,kresse1996vasp,kresse1999paw,klimes2010optb88,klimes2011vdw,nose1984,deng2023chgnet,kaplan2025matpes,larsen2017ase,berendsen1984,bitzek2006fire,schmidt2023alexandria,saal2013oqmd,song2021sde,choudhary2021alignn,ho2022cfg,choudhary2024atomgpt,hu2022lora,qwen3,jiang2023mistral,campbell2026atombench,widdowson2022amd,choudhary2023alignnff,chen2022m3gnet,simeon2023tensornet,batatia2025macemp0,neumann2024orb,park2024sevennet,yang2024mattersim,batatia2022mace,barrosoluque2024omat24,musaelian2023allegro,tan2026nequip,rhodes2025orbv3,batzner2022nequip}
\bibliography{main}

\clearpage
\begin{center}
{\Large\bfseries Supporting Information}
\end{center}
\setcounter{figure}{0}
\setcounter{table}{0}
\renewcommand{\thefigure}{S\arabic{figure}}
\renewcommand{\thetable}{S\arabic{table}}
\input{si_content}

\clearpage
\makeatletter
\acs@tocentry@print@aux
\makeatother

\end{document}

%% file: tables/sciglass_stats.tex
\newcommand{\sgN}{110}

\newcommand{\sgNOver}{85}
\newcommand{\sgNCapped}{47}

%% file: si_content.tex
\section*{S1. Extended methods}
\paragraph*{Glass selection and experimental reference.}
SciGlass compositions with a measured density were reduced to integer
ratios (resolution 1/6) and matched to JARVIS-DFT
crystals~\cite{choudhary2020jarvis} with the same reduced formula. For
each composition we used the matching crystal with the lowest formation
energy and excluded hypothetical cubic perovskite prototypes, which gives
352 compositions (Table~\ref{tab:funnel}). The experimental reference is
the median of all SciGlass density entries for a composition, and the
interquartile range is its uncertainty. ALIGNN-FF glasses were made for
all 352 compositions. The DFT benchmark uses the
compositions with at least two measurements and without Fe, Co, Ni, Mn,
Cr or Cu, because these runs are not spin-polarised (202 compositions).
Of these, the \sgN{} glasses finished so far contain 1 to 4 elements (3
elemental, 26 binary, 61 ternary, 20 quaternary) and cover silicates,
borates, phosphates, other oxides and chalcogenides; 91 of them also have
a measured glass transition temperature. Another 45 finished DFT glasses
have a single measurement, and five more contain Cu or Fe; they are
used only where stated. DFT runs for the remaining compositions are in
progress.

\paragraph*{DFT melt-quench.}
Calculations used VASP~\cite{kresse1996vasp} with PAW
potentials~\cite{kresse1999paw} and the OptB88vdW
functional~\cite{klimes2010optb88,klimes2011vdw}, with the plane-wave
cutoffs and POTCAR choices of JARVIS-DFT. Each JARVIS crystal was repeated
to at least about 9~\AA{} per side (60 to 160 atoms) and kept at the crystal
density. In the first step the cell was melted and quenched at fixed
volume with a Nos\'e thermostat~\cite{nose1984} at the $\Gamma$ point,
cooling linearly from 6000~K to 300~K over 2500 steps of 2~fs (5~ps,
about $1\times10^{15}$~K/s). In the second step the cell shape, volume and
positions were relaxed (cutoff 1.3 times the largest ENMAX, forces below
0.01~eV/\AA, at most 300 ionic steps). One structure was computed per
composition. For a reproduction set of seven systems we also tested a
third, constant-pressure stage: Langevin NPT at zero pressure for
3000 steps of 1.5~fs, either at 300~K or cooling from a material-specific
temperature (1200 to 3000~K) to 300~K, followed by the same relaxation.

\paragraph*{ALIGNN-FF melt-quench and the AmorphousMat database.}
ALIGNN-FF models trained on MPtrj~\cite{deng2023chgnet},
MatPES-PBE and MatPES-r$^2$SCAN~\cite{kaplan2025matpes} were run with
ASE~\cite{larsen2017ase}, using the same starting cells and temperature
schedule as DFT (Berendsen NVT~\cite{berendsen1984}, time constant 20~fs).
The quenched cells were relaxed with FIRE~\cite{bitzek2006fire} and a
variable cell to forces below 0.05~eV/\AA{} (at most 1000 steps). The step limit was reached by 47\% of the database glasses. On the reproduction set we ran three seeds per system and model, plus a variant with a 1~fs time step over 5000 steps, which keeps the same 5~ps quench. For the SciGlass comparison and the database we used the MatPES-PBE model and one seed. The database applies this protocol to JARVIS-DFT crystals and to Alexandria crystals on the convex hull~\cite{schmidt2023alexandria}, skipping cells with more than 400 atoms; OQMD~\cite{saal2013oqmd} hull crystals are in progress.

\paragraph*{Structure analysis.}
For each glass we computed partial pair distribution functions
$g_{\alpha\beta}(r)$ up to 8~\AA, the total $g(r)$, mean coordination
numbers and bond-angle distributions. Neighbours are atoms closer than
1.25 times the sum of their covalent radii; when a glass contains both
cations and anions (N, O, F, S, Cl, Se, Br, Te, I) only cation-anion
pairs are counted. Two total $g(r)$ curves are compared with the Wright
$R$ factor, $R=[\sum(g_1-g_2)^2/\sum g_1^2]^{1/2}$ for $r>1$~\AA.

\paragraph*{Training data and split.}
All generative models use the same data: ALIGNN-FF glasses from JARVIS
crystals whose relaxation converged, with at most 80 atoms and a density
between 0.5 and 1.3 times that of the parent crystal. They are split by
reduced formula into 13,058 training, 736 validation and 704 test glasses,
so no test composition is seen in training; the 704 test glasses cover
557 distinct compositions (some formulas have several parent crystals).

\paragraph*{ALIGNN-Inverse.}
ALIGNN-Inverse is a score-based diffusion model~\cite{song2021sde} from the
inverse-design module of ALIGNN~\cite{choudhary2021alignn}. It diffuses the
lattice through a denoising process on its log-symmetric matrix and the
fractional coordinates through a wrapped-normal score ($\sigma$ from 0.005
to 0.5) over 1000 steps, with the atom types fixed. The denoiser is an
ALIGNN network (3 ALIGNN and 3 graph-convolution layers, 256 features,
12-nearest-neighbour graph; 3.8 million parameters) that operates on
interatomic distances and bond angles and is conditioned on the
composition and the glass density. Both conditions are dropped at random
during training (15\% and 10\%), which enables classifier-free
guidance~\cite{ho2022cfg} at sampling time (scale 2.0) and sampling from
the composition alone. The model was trained for 200 epochs (batch size
32, learning rate $10^{-3}$, exponential moving average of the weights);
all results use the best-validation checkpoint saved during training, from
epoch 127 (validation loss 5.011); the best over the full run, at epoch
177 (4.990), differs by 0.4\%.

\paragraph*{Language models.}
Following AtomGPT~\cite{choudhary2024atomgpt}, we fine-tuned three
language models with low-rank adapters~\cite{hu2022lora} (rank 16,
$\alpha=16$, learning rate $2\times10^{-4}$, effective batch size 8, one
epoch, 4096 tokens) to write a glass as text: the three lattice lengths,
the three angles, and one line per atom with its element and fractional
coordinates (three decimals). AtomGPT-Inverse (Qwen3-4B~\cite{qwen3}) is given
the formula and the glass density, the same information as ALIGNN-Inverse.
AtomGPT-Inverse-X is given instead the parent JARVIS crystal (lattice and
fractional coordinates) and the supercell to build, and must choose the
density itself; it was trained from Qwen3-4B and from
Mistral-7B~\cite{jiang2023mistral}. Each model was trained on one NVIDIA
GB10 GPU (3.2, 8.8 and 10.2~h) and decoded greedily.

\paragraph*{Evaluation of generated glasses.}
Each test glass was generated once. ALIGNN-Inverse and AtomGPT-Inverse were
conditioned on the composition and the density of the ALIGNN-FF
reference glass; AtomGPT-Inverse-X was given the parent crystal. We report the
fraction of outputs that can be parsed and have the requested
composition, the density error, the shortest interatomic distance, the
cosine similarity between the radial distribution functions (0 to 6~\AA) of
the generated and reference glasses, the mean coordination number, and
the ccRMSD of AtomBench\cite{campbell2026atombench}. For the ccRMSD, the
distance between a generated and a reference glass is the largest absolute
difference between their average minimum distance (AMD)
vectors\cite{widdowson2022amd} over the first $k=100$ neighbours, and the
ccRMSD of a model is the root mean square of this distance over the test
glasses. The AMD is invariant to the choice of cell and ignores atom types,
so it scores every parsed output, including those with the wrong
composition. We left out HS (JVASP-7565), whose reference glass has a
density of 0.006~g/cm$^3$ and AMD distances of about 36~\AA{} to every
generated structure, which alone would set the root mean square. Two
baselines calibrate the similarity: a randomly chosen other test glass,
and random atomic positions in the reference cell. To detect ordered
output, we computed the fraction of fractional coordinates within 0.005 of
a multiple of 1/24 (which covers halves, thirds, quarters, sixths, eighths
and twelfths); for continuous, disordered coordinates this fraction is
about 0.24, and we call a structure grid-like when it exceeds 0.5. To test
whether generated glasses are physically sensible, we computed their
ALIGNN-FF (MatPES-PBE) energies as generated and after at most 300 FIRE
steps with a variable cell, relative to the relaxed melt-quench glass with
the same model. Wall times are medians over the database runs for
ALIGNN-FF and for an 80-atom glass on one NVIDIA GB10 GPU for ALIGNN-Inverse.

\section*{S2. Supporting figures}
\begin{figure}[t]
\includegraphics[width=\textwidth]{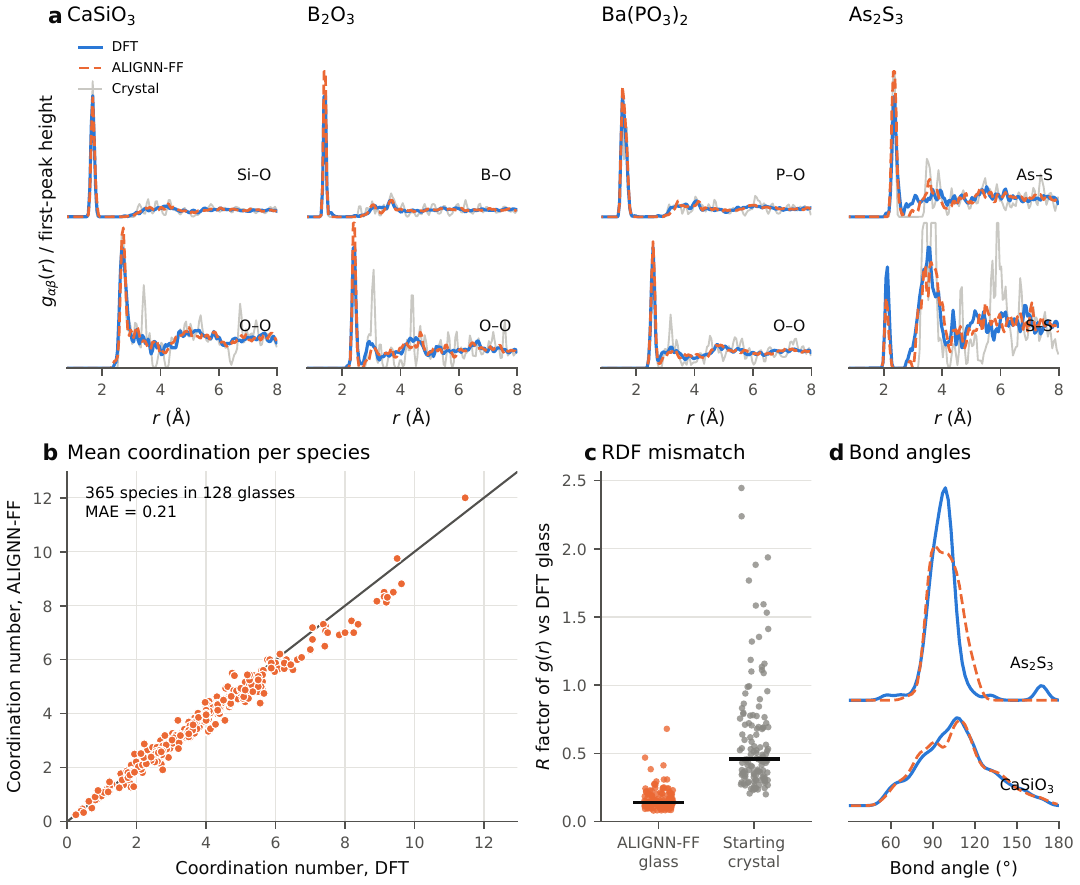}
\caption{\label{fig:s_structure}Local structure of DFT and ALIGNN-FF glasses (128 compositions):
(a) partial $g_{\alpha\beta}(r)$ (grey: crystal), (b) coordination
numbers, (c) $R$ factor of total $g(r)$ vs DFT (medians 0.14 and 0.46),
(d) bond-angle distributions.}
\end{figure}

\begin{figure}[t]
\includegraphics[width=\textwidth]{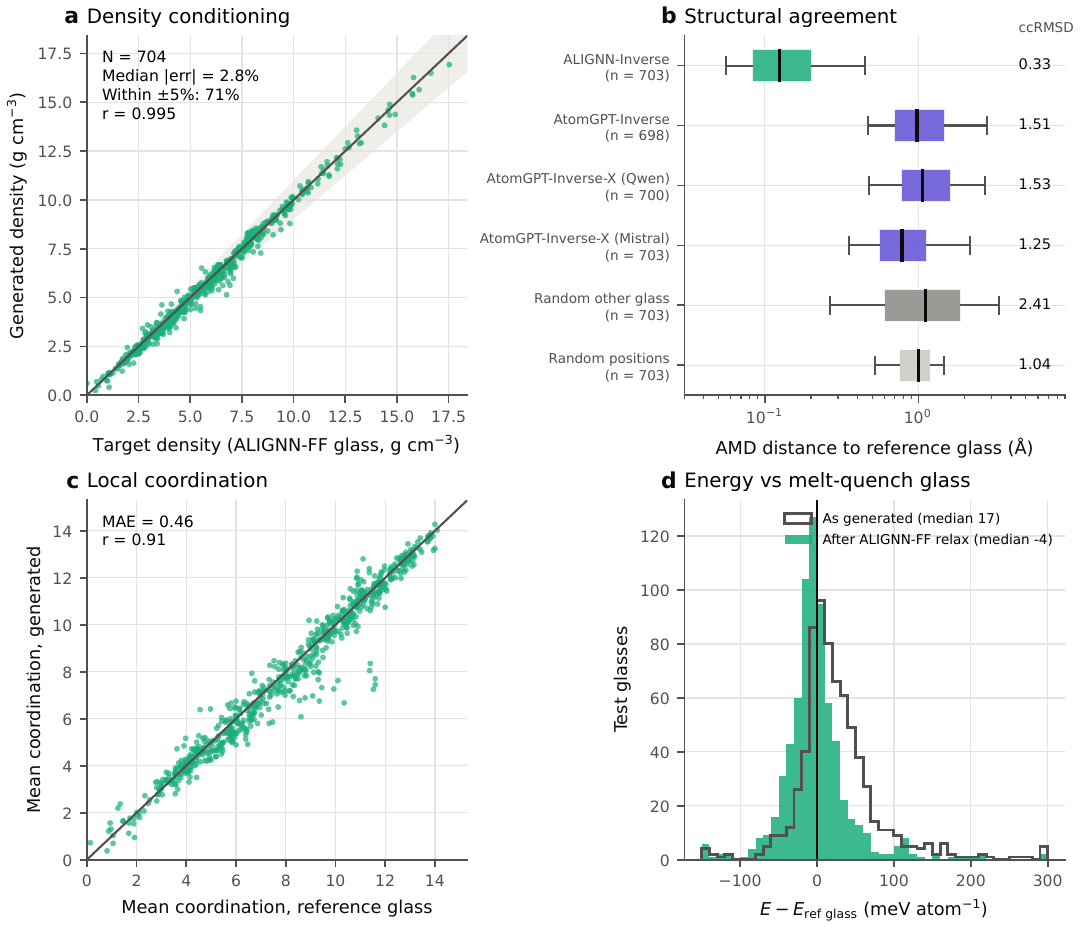}
\caption{\label{fig:s_generative}Generative models on the 704 held-out glasses. (a) ALIGNN-Inverse
density vs target, (b) AMD distance to the reference (numbers: ccRMSD),
(c) coordination numbers, (d) ALIGNN-FF energy vs the melt-quench glass,
before and after relaxation.}
\end{figure}

\clearpage
\section*{S3. Supporting tables}
\begin{table}[htbp]
\caption{\label{tab:funnel}Selection of SciGlass compositions.}
\begin{ruledtabular}
\begin{tabular}{lccc}
Stage & 1-2 el. & 3-4 el. & Total \\
\hline
Matched to a JARVIS-DFT crystal & 66 & 286 & 352 \\
$\geq$2 density measurements & 40 & 180 & 220 \\
No magnetic transition metal & 40 & 162 & 202 \\
DFT glasses completed (this work) & 29 & 81 & \sgN{} \\
\end{tabular}
\end{ruledtabular}
\end{table}

\begin{table}[htbp]
\caption{\label{tab:baselines}Density MAE against SciGlass on the DFT benchmark set for the
melt-quench methods and simple baselines.}
\begin{ruledtabular}
\footnotesize\setlength{\tabcolsep}{3pt}
\begin{tabular}{lccc}
Predictor & $N$ & MAE (g/cm$^3$) & MAE (\%) \\
\hline
\input{tables/tab_baselines.tex}
\end{tabular}
\end{ruledtabular}
\raggedright\footnotesize
$^a$Each glass is assigned the experimental density of another glass in
the set; mean over 1000 random permutations.
$^b$Uses the experimental densities of the same set, so these baselines are
fitted in-sample and are optimistic.
\end{table}

\begin{table}
\caption{\label{tab:repro}Densities (g/cm$^3$) of the reproduction set: two-step DFT, with an
NPT stage at 300~K (rt) or annealed, and ALIGNN-FF (MPtrj, mean $\pm$ s.d.
of 3 seeds).}
\begin{ruledtabular}
\begin{adjustbox}{max width=\linewidth}
\begin{tabular}{lcccccccccc}
 & & & & \multicolumn{3}{c}{DFT (OptB88vdW)} & \multicolumn{3}{c}{ALIGNN-FF (MPtrj)} & \\
\cline{5-7}\cline{8-10}
Material & JVASP & $N$ & $\rho_\mathrm{cryst}$ & two-step & NPT rt & NPT anneal & two-step & NPT rt & NPT anneal & Exp. \\
\hline
\input{tables/tab_repro.tex}
\end{tabular}
\end{adjustbox}
\end{ruledtabular}
\footnotesize{$^a$Range for deposited films.}
\end{table}

\begin{table}
\caption{\label{tab:sciglass}DFT and ALIGNN-FF densities (g/cm$^3$) against SciGlass (median,
interquartile range, $n_\mathrm{exp}$) for the \sgN{} benchmark glasses;
Err.\ in \%, $T_g$ in K; $^\dagger$300-step relaxation limit reached.}
\begin{ruledtabular}
\footnotesize\setlength{\tabcolsep}{3pt}
\begin{adjustbox}{max width=\linewidth,max totalheight=0.84\textheight}
\begin{tabular}{lcccccccccc}
Glass & JVASP & $N$ & $\rho_\mathrm{cryst}$ & $\rho_\mathrm{AFF}$ & $\rho_\mathrm{DFT}$ & $\rho_\mathrm{exp}$ & $n_\mathrm{exp}$ & AFF Err. (\%) & DFT Err. (\%) & $T_g$ (K) \\
\hline
\input{tables/tab_sciglass.tex}
\end{tabular}
\end{adjustbox}
\end{ruledtabular}
\end{table}

\begin{table}
{\centering\small TABLE~\ref{tab:sciglass} (continued).\par}
\begin{ruledtabular}
\footnotesize\setlength{\tabcolsep}{3pt}
\begin{adjustbox}{max width=\linewidth,max totalheight=0.84\textheight}
\begin{tabular}{lcccccccccc}
Glass & JVASP & $N$ & $\rho_\mathrm{cryst}$ & $\rho_\mathrm{AFF}$ & $\rho_\mathrm{DFT}$ & $\rho_\mathrm{exp}$ & $n_\mathrm{exp}$ & AFF Err. (\%) & DFT Err. (\%) & $T_g$ (K) \\
\hline
\input{tables/tab_sciglass_b.tex}
\end{tabular}
\end{adjustbox}
\end{ruledtabular}
\end{table}

\begin{table}
\caption{\label{tab:alignnff}ALIGNN-FF against DFT on the reproduction set (6 systems $\times$ 3
seeds): RMS $g(r)$ difference, density and coordination differences, and
seed-to-seed density s.d.\ $\sigma$ (g/cm$^3$).}
\begin{ruledtabular}
\begin{adjustbox}{max width=\columnwidth}
\begin{tabular}{llccccc}
Model & Schedule & Runs & RDF & $|\Delta\rho|$ (\%) & $|\Delta\mathrm{CN}|$ & $\sigma$ \\
\hline
\input{tables/tab_alignnff_models.tex}
\end{tabular}
\end{adjustbox}
\end{ruledtabular}
\end{table}

\begin{table}
\caption{\label{tab:llm}Generative models on the 704 held-out glasses: parsed and
correct-composition outputs, density error, short contacts, ccRMSD, RDF
similarity and grid-like fraction (coordinates on multiples of 1/24).}
\begin{ruledtabular}
\begin{adjustbox}{max width=\linewidth}
\begin{tabular}{llccccccc}
Model & Input & Parsed & Comp. & $|\Delta\rho|$ & $d_\mathrm{min}<1$~\AA{} & ccRMSD & RDF & Grid \\
 & & (\%) & (\%) & (\%) & (\%) & (\AA) & & (\%) \\
\hline
\input{tables/tab_llm.tex}
\end{tabular}
\end{adjustbox}
\end{ruledtabular}
\raggedright\footnotesize $^a$Atom types are fixed by construction. ccRMSD excludes HS (JVASP-7565).

\end{table}

\begin{table}[htbp]
\caption{\label{tab:uff}Force fields in Figure~2d: checkpoint, training data,
density MAE against SciGlass on the \sgN{} benchmark glasses, and GPU hours
for all \sgN{} melt-quenches and relaxations.}
\begin{ruledtabular}
\begin{adjustbox}{max width=\linewidth}
\begin{tabular}{llllcc}
Model & Checkpoint & Training data & Refs. & MAE (g/cm$^3$) & GPU h \\
\hline
\input{tables/tab_uff_models.tex}
\end{tabular}
\end{adjustbox}
\end{ruledtabular}
\raggedright\footnotesize Same melt-quench and relaxation protocol for all
models (single precision, one seed). UMA-S 1.2.1 was also run but had not completed all \sgN{}
glasses and is not shown.
\end{table}

\begin{table}[htbp]
\caption{\label{tab:software}Software and model versions.}
\begin{ruledtabular}
\begin{adjustbox}{max width=\linewidth}
\begin{tabular}{lll}
Component & Version & Used for \\
\hline
VASP & 6.5.1 & DFT melt-quench and relaxation (OptB88vdW, PAW) \\
ALIGNN (\texttt{alignn}) & 2026.11.2 (commit aa84f66) & ALIGNN-FF melt-quench, AmorphousMat, ALIGNN-Inverse \\
jarvis-tools & 2026.6.12 & Structures (\texttt{dft\_3d}, \texttt{alex\_pbe\_hull}), I/O \\
ASE & 3.30.0 & MD (Berendsen NVT) and FIRE relaxation \\
PyTorch & 2.14.1 (2.13.0 for fairchem) & Force fields and ALIGNN-Inverse \\
mace-torch & 0.3.17 & MACE-MP-0, MACE-MPA-0, MACE-OMAT-0 \\
chgnet & 0.4.2 & CHGNet (model 0.3.0) \\
matgl & 4.1.4 & M3GNet and TensorNet (MatPES-PBE) \\
sevenn & 0.13.0 & SevenNet-0, -l3i5, -MF-ompa \\
orb-models & 0.5.5 & ORB v2, ORB v3 (MPA, OMat) \\
mattersim & 1.2.3 & MatterSim 1M, 5M \\
nequip / nequip-allegro & 0.19.2 / 0.8.3 & NequIP-OAM-L, -XL, Allegro-OAM-L \\
upet, fairchem-core & 0.3.1, 2.27.0 & PET, UMA (UMA not complete; not shown) \\
transformers / peft / accelerate & 5.24.0 / 0.22.0 / 1.16.0 & AtomGPT-Inverse fine-tuning and decoding \\
\end{tabular}
\end{adjustbox}
\end{ruledtabular}
\end{table}

%% file: tables/tab_baselines.tex
Random guess (shuffled exp.)$^a$ & 110 & 1.38 & 40.0 \\
Set mean density for every glass$^b$ & 110 & 1.04 & 30.8 \\
Set median density for every glass$^b$ & 110 & 1.02 & 27.7 \\
Parent JARVIS-DFT crystal & 110 & 0.38 & 10.9 \\
Parent crystal $\times$ 0.934$^b$ & 110 & 0.26 & 7.5 \\
ALIGNN-FF melt-quench & 110 & 0.21 & 5.7 \\
DFT melt-quench (this work) & 110 & 0.21 & 6.0 \\

%% file: tables/tab_repro.tex
Si & 1002 & 64 & 2.250 & 2.238 & 2.238 & 2.396 & 2.281 $\pm$ 0.025 & 2.299 $\pm$ 0.013 & 2.394 $\pm$ 0.035 & 2.287 \\
SiC & 8118 & 72 & 3.151 & 2.860 & 2.819 & 2.833 & 2.838 $\pm$ 0.066 & 2.779 $\pm$ 0.047 & 2.261 $\pm$ 0.084 & 2.83-2.99$^a$ \\
AlN & 39 & 72 & 3.195 & 3.078 & 3.078 & 3.212 & 3.049 $\pm$ 0.075 & 2.939 $\pm$ 0.027 & 2.786 $\pm$ 0.115 & 2.8-3.0$^a$ \\
SiO$_{2}$ & 41 & 72 & 2.602 & 2.469 & 2.469 & 2.470 & 2.492 $\pm$ 0.028 & 2.489 $\pm$ 0.028 & 2.452 $\pm$ 0.028 & 2.20 \\
GaAs & 1174 & 64 & 5.102 & 5.229 & - & - & 5.172 $\pm$ 0.083 & 5.053 $\pm$ 0.033 & 4.771 $\pm$ 0.049 & - \\
ZnO & 1195 & 72 & 5.520 & 5.441 & 5.482 & 5.298 & 5.305 $\pm$ 0.021 & 5.367 $\pm$ 0.089 & 5.350 $\pm$ 0.062 & - \\
B$_{2}$O$_{3}$ & 152827 & 60 & 2.554 & 2.233 & 2.181 & 2.124 & 2.173 $\pm$ 0.150 & 2.002 $\pm$ 0.077 & 1.891 $\pm$ 0.082 & 1.83 \\

%% file: tables/tab_sciglass.tex
AlLiO$_{4}$Si & 140415 & 84 & 2.29 & 2.322 & 2.444 & 2.440 (2.43-2.45) & 12 & -4.8 & +0.2 & 923 \\
Ca$_{3}$Na$_{2}$O$_{16}$Si$_{6}$ & 96947 & 108 & 2.70 & 2.604 & 2.690 & 2.695 (2.66-2.70) & 6 & -3.4 & -0.2 & 862 \\
Cl$_{2}$Te$_{3}$ & 154895 & 80 & 4.67 & 4.157 & 4.623$^\dagger$ & 4.630 (4.60-4.63) & 3 & -10.2 & -0.2 & 355 \\
O$_{8}$Si$_{2}$Sr$_{2}$Ti & 171230 & 104 & 3.75 & 3.528 & 3.649$^\dagger$ & 3.660 (3.32-3.76) & 3 & -3.6 & -0.3 & 1038 \\
Na$_{2}$O$_{7}$P$_{2}$Zn & 88283 & 96 & 3.06 & 2.886 & 3.012$^\dagger$ & 3.000 (2.97-3.03) & 2 & -3.8 & +0.4 & 582 \\
Na$_{2}$O$_{9}$Te$_{4}$ & 98732 & 120 & 5.05 & 4.514 & 4.876$^\dagger$ & 4.855 (4.80-4.90) & 20 & -7.0 & +0.4 & 525 \\
Na$_{2}$O$_{5}$Te$_{2}$ & 98028 & 144 & 4.66 & 4.171 & 4.402 & 4.367 (4.17-4.42) & 9 & -4.5 & +0.8 & 492 \\
AsS$_{3}$ & 139736 & 72 & 3.17 & 2.532 & 2.711$^\dagger$ & 2.686 (2.67-2.71) & 9 & -5.7 & +0.9 & 384 \\
Li$_{4}$O$_{4}$Si & 163498 & 144 & 2.37 & 2.242 & 2.263 & 2.282 (2.26-2.29) & 3 & -1.8 & -0.9 & 470 \\
AsSe$_{2}$ & 137196 & 72 & 5.49 & 4.410 & 4.604 & 4.561 (4.55-4.58) & 6 & -3.3 & +1.0 & 413 \\
O$_{8}$Te$_{3}$Zn$_{2}$ & 170834 & 104 & 5.51 & 5.256 & 5.409 & 5.350 (5.28-5.44) & 11 & -1.8 & +1.1 & 620 \\
S & 95268 & 128 & 2.10 & 1.796 & 1.971$^\dagger$ & 1.950 (1.89-2.02) & 5 & -7.9 & +1.1 & 248 \\
AgAsSe$_{2}$ & 15393 & 108 & 6.49 & 5.508 & 5.700$^\dagger$ & 5.768 (5.76-5.78) & 2 & -4.5 & -1.2 & - \\
BiGeO$_{4}$ & 178696 & 108 & 6.65 & 6.030 & 6.881 & 6.800 (6.41-7.08) & 3 & -11.3 & +1.2 & - \\
CaMgO$_{6}$Si$_{2}$ & 57277 & 80 & 2.83 & 2.796 & 2.885 & 2.850 (2.83-2.85) & 23 & -1.9 & +1.2 & 995 \\
BaO$_{6}$P$_{2}$ & 97365 & 144 & 3.88 & 3.401 & 3.679$^\dagger$ & 3.632 (3.60-3.66) & 69 & -6.4 & +1.3 & 736 \\
As$_{2}$Se & 137195 & 96 & 6.13 & 4.808 & 4.910 & 4.840 (4.41-4.85) & 3 & -0.7 & +1.4 & 418 \\
P$_{2}$Se$_{5}$ & 5590 & 112 & 4.03 & 3.685 & 3.863$^\dagger$ & 3.810 (3.79-3.85) & 11 & -3.3 & +1.4 & 353 \\
AsISe & 118867 & 72 & 5.21 & 4.427 & 4.597 & 4.528 (4.51-4.54) & 10 & -2.2 & +1.5 & 330 \\
BKO$_{6}$Si$_{2}$ & 90899 & 80 & 2.70 & 2.462 & 2.446 & 2.483 (2.46-2.50) & 10 & -0.8 & -1.5 & 906 \\
B$_{2}$Li$_{4}$O$_{5}$ & 46046 & 88 & 2.19 & 2.078 & 2.131 & 2.097 (2.09-2.11) & 24 & -0.9 & +1.6 & 565 \\
As & 822 & 108 & 5.41 & 4.736 & 5.018 & 5.110 (4.77-5.73) & 3 & -7.3 & -1.8 & 616 \\
B$_{2}$Na$_{4}$O$_{5}$ & 12806 & 88 & 2.57 & 2.291 & 2.433 & 2.390 (2.36-2.42) & 12 & -4.2 & +1.8 & 534 \\
Na$_{2}$O$_{3}$Si & 9609 & 96 & 2.59 & 2.446 & 2.608 & 2.562 (2.56-2.57) & 24 & -4.5 & +1.8 & 694 \\
AgAsS$_{2}$ & 49169 & 72 & 4.70 & 4.113 & 4.472 & 4.560 (4.51-4.64) & 14 & -9.8 & -1.9 & 426 \\
Al$_{2}$CaO$_{8}$Si$_{2}$ & 145434 & 104 & 2.69 & 2.720 & 2.746 & 2.694 (2.66-2.70) & 23 & +1.0 & +1.9 & 1129 \\
O$_{10}$P$_{3}$Pb$_{2}$ & 168274 & 120 & 5.48 & 4.813 & 4.946$^\dagger$ & 5.042 (4.92-5.18) & 12 & -4.6 & -1.9 & - \\
CdO$_{6}$P$_{2}$ & 97429 & 144 & 3.81 & 3.471 & 3.663$^\dagger$ & 3.738 (3.63-3.92) & 18 & -7.1 & -2.0 & 724 \\
AgPS$_{3}$ & 9718 & 80 & 3.64 & 3.118 & 3.377 & 3.450 (3.35-3.58) & 3 & -9.6 & -2.1 & 464 \\
B$_{2}$O$_{5}$Pb$_{2}$ & 143645 & 108 & 7.01 & 6.371 & 6.639$^\dagger$ & 6.780 (6.42-6.86) & 36 & -6.0 & -2.1 & 592 \\
CaO$_{3}$Si & 164055 & 120 & 3.06 & 2.841 & 2.839$^\dagger$ & 2.900 (2.89-2.92) & 34 & -2.0 & -2.1 & 1052 \\
Al$_{4}$Mg$_{2}$O$_{18}$Si$_{5}$ & 98581 & 116 & 2.46 & 2.446 & 2.567 & 2.628 (2.61-2.65) & 10 & -6.9 & -2.3 & 1083 \\
B$_{3}$O$_{6}$Sm & 97773 & 160 & 4.64 & 4.227 & 4.541 & 4.441 (4.43-4.63) & 4 & -4.8 & +2.3 & 961 \\
BNa$_{3}$O$_{3}$ & 59117 & 112 & 2.50 & 2.337 & 2.348$^\dagger$ & 2.404 (2.39-2.45) & 12 & -2.8 & -2.3 & 507 \\
S$_{3}$Sb$_{2}$ & 4285 & 60 & 4.51 & 4.054 & 4.112 & 4.210 (4.15-4.22) & 10 & -3.7 & -2.3 & 483 \\
Mo$_{2}$O$_{11}$P$_{2}$ & 145084 & 120 & 3.47 & 3.055 & 3.345$^\dagger$ & 3.268 (3.22-3.28) & 13 & -6.5 & +2.4 & 695 \\
AsS$_{2}$Tl & 21527 & 64 & 5.36 & 4.645 & 5.232 & 5.370 (5.36-5.42) & 12 & -13.5 & -2.6 & 388 \\
O$_{9}$P$_{3}$Pr & 166539 & 104 & 3.53 & 3.272 & 3.433$^\dagger$ & 3.345 (3.31-3.56) & 4 & -2.2 & +2.6 & 898 \\
Bi$_{2}$GeO$_{5}$ & 154390 & 128 & 8.05 & 7.536 & 7.788 & 7.573 (7.46-7.69) & 2 & -0.5 & +2.8 & 723 \\
Li$_{2}$O$_{3}$Si & 21530 & 96 & 2.51 & 2.329 & 2.415 & 2.349 (2.33-2.35) & 11 & -0.9 & +2.8 & 712 \\
BBaO$_{3}$ & 181266 & 120 & 4.40 & 4.178 & 4.368$^\dagger$ & 4.500 (4.50-4.50) & 4 & -7.2 & -2.9 & - \\
CaO$_{6}$P$_{2}$ & 97463 & 72 & 2.87 & 2.552 & 2.727 & 2.650 (2.63-2.67) & 53 & -3.7 & +2.9 & 801 \\
NaO$_{3}$P & 162076 & 60 & 2.69 & 2.285 & 2.583$^\dagger$ & 2.509 (2.50-2.52) & 95 & -8.9 & +3.0 & 557 \\
BO$_{3}$Sb & 50826 & 80 & 4.56 & 4.296 & 4.227 & 4.090 (4.03-4.24) & 5 & +5.0 & +3.3 & 571 \\
As$_{2}$Cd & 1207 & 96 & 5.59 & 5.557 & 5.712 & 5.910 (5.91-5.91) & 3 & -6.0 & -3.4 & 560 \\
B$_{4}$Li$_{2}$O$_{7}$ & 98542 & 104 & 2.44 & 2.316 & 2.348 & 2.270 (2.24-2.28) & 38 & +2.0 & +3.4 & 760 \\
AlNaO$_{4}$Si & 27529 & 112 & 2.34 & 2.444 & 2.587$^\dagger$ & 2.497 (2.49-2.50) & 22 & -2.1 & +3.6 & 1063 \\
AsS$_{2}$ & 139732 & 72 & 2.89 & 2.599 & 3.054$^\dagger$ & 2.949 (2.93-2.98) & 10 & -11.9 & +3.6 & 423 \\
GeS & 2169 & 72 & 4.02 & 3.633 & 3.615$^\dagger$ & 3.490 (3.49-3.49) & 2 & +4.1 & +3.6 & 589 \\
Li$_{2}$O$_{5}$Si$_{2}$ & 20967 & 144 & 2.41 & 2.346 & 2.431 & 2.346 (2.34-2.35) & 95 & -0.0 & +3.6 & 727 \\
O$_{5}$V$_{2}$ & 142566 & 126 & 3.40 & 2.848 & 3.067$^\dagger$ & 2.960 (2.95-3.35) & 7 & -3.8 & +3.6 & 483 \\
LaO$_{9}$P$_{3}$ & 97968 & 104 & 3.44 & 3.122 & 3.433$^\dagger$ & 3.310 (3.26-3.36) & 16 & -5.7 & +3.7 & 887 \\
Se & 7804 & 81 & 4.93 & 3.868 & 4.440 & 4.280 (4.26-4.29) & 75 & -9.6 & +3.7 & 313 \\
GeS$_{3}$Sn & 14160 & 80 & 3.83 & 3.562 & 3.745$^\dagger$ & 3.900 (3.86-3.94) & 3 & -8.7 & -4.0 & 550 \\
AsTe & 78275 & 64 & 6.34 & 5.282 & 5.710 & 5.480 (5.37-5.49) & 13 & -3.6 & +4.2 & 405 \\

%% file: tables/tab_sciglass_b.tex
O$_{3}$Sb$_{2}$ & 14096 & 80 & 5.74 & 4.909 & 5.274 & 5.063 (5.06-5.19) & 9 & -3.0 & +4.2 & 528 \\
O$_{9}$P$_{2}$Te$_{2}$ & 137249 & 104 & 4.43 & 3.988 & 4.242 & 4.072 (4.06-4.12) & 4 & -2.1 & +4.2 & 672 \\
Ge$_{2}$SeTe & 103094 & 108 & 5.82 & 5.136 & 5.304 & 5.085 (5.03-5.14) & 2 & +1.0 & +4.3 & 545 \\
O$_{2}$Te & 9137 & 96 & 5.92 & 5.322 & 5.405$^\dagger$ & 5.178 (4.96-5.62) & 22 & +2.8 & +4.4 & 589 \\
Sb$_{2}$Se$_{3}$ & 1100 & 60 & 5.64 & 5.086 & 5.183 & 5.420 (5.33-5.67) & 5 & -6.2 & -4.4 & - \\
Na$_{2}$O$_{5}$Si$_{2}$ & 97820 & 144 & 2.58 & 2.430 & 2.604$^\dagger$ & 2.491 (2.48-2.50) & 133 & -2.4 & +4.5 & 728 \\
CaO$_{6}$V$_{2}$ & 106880 & 108 & 3.20 & 2.945 & 3.229$^\dagger$ & 3.080 (3.07-3.74) & 4 & -4.4 & +4.8 & 630 \\
K$_{2}$O$_{9}$Si$_{4}$ & 164313 & 120 & 2.38 & 2.339 & 2.505 & 2.390 (2.38-2.39) & 41 & -2.1 & +4.8 & 771 \\
Ag$_{2}$GeS$_{3}$ & 10587 & 96 & 4.70 & 4.444 & 4.708 & 4.950 (4.93-4.99) & 5 & -10.2 & -4.9 & 577 \\
Na$_{2}$O$_{8}$Si$_{3}$Zn & 166867 & 112 & 3.01 & 2.905 & 3.017 & 2.875 (2.85-2.92) & 4 & +1.0 & +4.9 & 783 \\
B$_{2}$Bi$_{2}$O$_{7}$ & 50502 & 88 & 6.84 & 6.507 & 6.525 & 6.211 (5.89-6.67) & 20 & +4.8 & +5.1 & - \\
AsSe & 63490 & 64 & 4.71 & 4.322 & 4.766$^\dagger$ & 4.530 (4.51-4.53) & 35 & -4.6 & +5.2 & 443 \\
GePbS$_{3}$ & 29769 & 80 & 4.92 & 4.717 & 4.912$^\dagger$ & 5.180 (5.14-5.37) & 5 & -8.9 & -5.2 & - \\
AsSe$_{3}$ & 137201 & 72 & 5.08 & 4.395 & 4.742$^\dagger$ & 4.490 (4.47-4.49) & 13 & -2.1 & +5.6 & 385 \\
BLiO$_{2}$ & 12790 & 128 & 2.86 & 2.460 & 2.366$^\dagger$ & 2.240 (2.22-2.29) & 34 & +9.8 & +5.6 & 690 \\
As$_{2}$S$_{3}$ & 177390 & 80 & 3.27 & 2.968 & 3.367$^\dagger$ & 3.186 (3.17-3.19) & 114 & -6.8 & +5.7 & 470 \\
K$_{2}$O$_{8}$Si$_{3}$Zn & 132889 & 112 & 2.91 & 2.728 & 2.938 & 2.780 (2.75-2.81) & 2 & -1.9 & +5.7 & 888 \\
Al$_{2}$CaO$_{4}$ & 97780 & 112 & 2.97 & 2.970 & 3.047 & 2.880 (2.87-3.06) & 5 & +3.1 & +5.8 & 1141 \\
As$_{4}$Se$_{3}$ & 61044 & 112 & 4.47 & 4.287 & 4.825$^\dagger$ & 4.550 (4.45-4.66) & 5 & -5.8 & +6.0 & 409 \\
As$_{2}$O$_{3}$ & 143108 & 160 & 4.06 & 3.660 & 3.940$^\dagger$ & 3.702 (3.70-3.71) & 6 & -1.1 & +6.4 & 439 \\
AgS$_{2}$Sb & 9447 & 96 & 5.15 & 4.580 & 5.015$^\dagger$ & 5.400 (5.40-5.40) & 2 & -15.2 & -7.1 & 443 \\
AlCaO$_{5}$Si & 112601 & 128 & 3.25 & 2.943 & 3.026 & 2.823 (2.78-2.85) & 5 & +4.3 & +7.2 & - \\
Al$_{2}$O$_{11}$Si$_{4}$ & 12160 & 68 & 2.54 & 2.414 & 2.582 & 2.405 (2.38-2.43) & 2 & +0.4 & +7.4 & - \\
BNaO$_{4}$Si & 97413 & 84 & 2.89 & 2.598 & 2.715 & 2.529 (2.52-2.54) & 19 & +2.7 & +7.4 & 806 \\
O$_{5}$PV & 140559 & 112 & 3.32 & 2.931 & 3.035 & 2.812 (2.80-2.85) & 27 & +4.2 & +7.9 & 714 \\
LiNdO$_{12}$P$_{4}$ & 97529 & 144 & 3.33 & 3.178 & 3.410$^\dagger$ & 3.158 (3.13-3.18) & 2 & +0.6 & +8.0 & - \\
O$_{4}$PPb & 116466 & 144 & 6.41 & 5.288 & 5.911 & 5.467 (5.35-5.67) & 4 & -3.3 & +8.1 & - \\
As$_{2}$Te$_{3}$ & 9156 & 60 & 5.93 & 5.375 & 6.001 & 5.539 (5.53-5.57) & 11 & -3.0 & +8.3 & 388 \\
MgO$_{3}$Si & 97973 & 160 & 3.16 & 2.908 & 2.963 & 2.730 (2.71-2.74) & 6 & +6.5 & +8.5 & 1056 \\
O$_{7}$Rb$_{6}$Si$_{2}$ & 98363 & 60 & 3.94 & 3.480 & 3.837 & 3.530 (3.48-3.54) & 3 & -1.4 & +8.7 & - \\
O$_{5}$PTe & 164842 & 112 & 4.35 & 3.873 & 4.311 & 3.950 (3.91-4.28) & 7 & -2.0 & +9.1 & - \\
O$_{9}$Te$_{2}$V$_{2}$ & 97920 & 104 & 4.87 & 4.174 & 4.780$^\dagger$ & 4.330 (4.26-4.40) & 7 & -3.6 & +10.4 & 530 \\
PSe & 5596 & 64 & 3.42 & 3.217 & 3.614$^\dagger$ & 3.272 (3.26-3.32) & 8 & -1.7 & +10.4 & 454 \\
B$_{2}$CdO$_{4}$ & 98674 & 112 & 5.26 & 4.503 & 4.742 & 4.270 (3.98-4.45) & 13 & +5.5 & +11.0 & 764 \\
O$_{7}$P$_{2}$Si & 97338 & 160 & 3.09 & 2.724 & 2.810$^\dagger$ & 2.521 (2.52-2.66) & 3 & +8.0 & +11.5 & - \\
O$_{6}$V$_{2}$Zn & 101253 & 108 & 4.35 & 3.608 & 3.916 & 3.510 (3.50-3.73) & 3 & +2.8 & +11.6 & 542 \\
O$_{8}$P$_{2}$Zn$_{3}$ & 164293 & 104 & 3.92 & 3.791 & 3.939$^\dagger$ & 3.525 (3.22-4.39) & 4 & +7.6 & +11.7 & 774 \\
As$_{2}$Se$_{3}$ & 151354 & 60 & 5.21 & 4.060 & 5.150$^\dagger$ & 4.600 (4.57-4.62) & 114 & -11.7 & +12.0 & 453 \\
Al$_{2}$Mg$_{3}$O$_{12}$Si$_{3}$ & 177958 & 160 & 3.51 & 3.109 & 3.079$^\dagger$ & 2.732 (2.67-2.77) & 4 & +13.8 & +12.7 & 1056 \\
NaO$_{6}$Si$_{2}$Ti & 154743 & 160 & 3.38 & 3.003 & 3.182 & 2.820 (2.81-2.84) & 3 & +6.5 & +12.9 & - \\
O$_{6}$P$_{2}$Zn & 10224 & 144 & 3.56 & 2.965 & 3.233$^\dagger$ & 2.865 (2.84-2.93) & 62 & +3.5 & +12.9 & 708 \\
AlNaO$_{8}$Si$_{3}$ & 140848 & 104 & 2.61 & 2.483 & 2.693 & 2.376 (2.37-2.39) & 21 & +4.5 & +13.3 & 1079 \\
GaLiO$_{6}$Si$_{2}$ & 154960 & 160 & 3.67 & 3.229 & 3.304 & 2.915 (2.91-3.02) & 4 & +10.8 & +13.3 & - \\
B$_{2}$O$_{4}$Sr & 97949 & 84 & 4.34 & 3.592 & 3.832 & 3.367 (3.20-3.53) & 4 & +6.7 & +13.8 & 793 \\
MgO$_{6}$V$_{2}$ & 107638 & 108 & 3.64 & 3.224 & 3.347$^\dagger$ & 2.940 (2.83-2.94) & 3 & +9.7 & +13.9 & 573 \\
KS$_{2}$Sb & 3162 & 128 & 3.22 & 2.906 & 3.151$^\dagger$ & 3.697 (3.69-3.70) & 2 & -21.4 & -14.8 & 473 \\
AlNaO$_{6}$Si$_{2}$ & 58320 & 160 & 3.25 & 2.727 & 2.798$^\dagger$ & 2.431 (2.42-2.44) & 14 & +12.2 & +15.1 & 1072 \\
B$_{2}$S$_{3}$ & 30452 & 120 & 2.18 & 1.916 & 1.977 & 1.700 (1.70-1.71) & 7 & +12.7 & +16.3 & 567 \\
CaGe$_{2}$O$_{5}$ & 154346 & 128 & 4.75 & 4.358 & 4.571 & 3.925 (3.63-4.22) & 2 & +11.0 & +16.5 & - \\
AlLiO$_{6}$Si$_{2}$ & 61675 & 160 & 3.14 & 2.815 & 2.837 & 2.380 (2.37-2.41) & 23 & +18.3 & +19.2 & 972 \\
CaF$_{2}$ & 20800 & 96 & 3.17 & 3.009 & 3.119 & 2.610 (2.40-2.82) & 2 & +15.3 & +19.5 & - \\
Na$_{2}$O$_{7}$Si$_{3}$ & 49223 & 96 & 3.24 & 2.765 & 2.914 & 2.430 (2.42-2.44) & 129 & +13.8 & +19.9 & 745 \\
Al$_{2}$O$_{7}$Si$_{2}$ & 50014 & 88 & 3.11 & 2.928 & 3.104 & 2.560 (2.56-2.65) & 3 & +14.4 & +21.3 & - \\
B$_{2}$O$_{3}$ & 152827 & 60 & 2.55 & 1.880 & 2.233 & 1.830 (1.81-1.84) & 144 & +2.7 & +22.0 & 533 \\
STl & 12062 & 108 & 7.69 & 6.083 & 6.793$^\dagger$ & 5.570 (3.37-7.78) & 2 & +9.2 & +22.0 & 309 \\
\hline
MAE (g/cm$^3$; \%) & & & 0.38 & 0.21 & 0.21 & & & 5.7 & 6.0 & \\

%% file: tables/tab_alignnff_models.tex
ALIGNN-FF (MPtrj) & DFT schedule & 18 & 0.284 & 2.0 & 0.13 & 0.050 \\
ALIGNN-FF (MPtrj) & 1 fs & 18 & 0.251 & 2.2 & 0.10 & 0.059 \\
ALIGNN-FF (MatPES-PBE) & DFT schedule & 18 & 0.279 & 1.9 & 0.07 & 0.055 \\
ALIGNN-FF (MatPES-PBE) & 1 fs & 18 & 0.268 & 2.8 & 0.09 & 0.062 \\
ALIGNN-FF (MatPES-r$^2$SCAN) & DFT schedule & 18 & 0.311 & 3.2 & 0.12 & 0.038 \\
ALIGNN-FF (MatPES-r$^2$SCAN) & 1 fs & 18 & 0.318 & 2.5 & 0.12 & 0.058 \\

%% file: tables/tab_llm.tex
ALIGNN-Inverse & composition + density & 100.0 & 100.0$^a$ & 2.8 & 1.4 & 0.33 & 0.95 & 0.0 \\
AtomGPT-Inverse (Qwen3-4B) & formula + density & 99.3 & 64.9 & 11.7 & 13.6 & 1.51 & 0.20 & 95.0 \\
AtomGPT-Inverse-X (Qwen3-4B) & crystal + supercell & 99.4 & 40.3 & 16.4 & 41.9 & 1.53 & 0.21 & 96.1 \\
AtomGPT-Inverse-X (Mistral-7B) & crystal + supercell & 100.0 & 63.6 & 7.9 & 23.3 & 1.25 & 0.26 & 94.6 \\

%% file: tables/tab_uff_models.tex
ALIGNN-FF & \texttt{MatPES-PBE (this work)} & MatPES-PBE & \cite{choudhary2023alignnff,kaplan2025matpes} & 0.209 & 7.0 \\
M3GNet & \texttt{M3GNet-PES-MatPES-PBE-2025.2} & MatPES-PBE & \cite{chen2022m3gnet,kaplan2025matpes} & 0.220 & 2.1 \\
TensorNet & \texttt{TensorNet-PES-MatPES-PBE-2025.3} & MatPES-PBE & \cite{simeon2023tensornet,kaplan2025matpes} & 0.224 & 6.2 \\
MACE-MP-0 & \texttt{medium} & MPtrj & \cite{batatia2025macemp0,deng2023chgnet} & 0.243 & 8.1 \\
CHGNet & \texttt{0.3.0} & MPtrj & \cite{deng2023chgnet} & 0.245 & 3.4 \\
ORB v2 & \texttt{orb\_v2} & MPtrj + Alexandria & \cite{neumann2024orb,schmidt2023alexandria} & 0.265 & 1.2 \\
SevenNet-0 & \texttt{7net-0} & MPtrj & \cite{park2024sevennet} & 0.275 & 6.8 \\
MatterSim 1M & \texttt{v1.0.0-1M} & MatterSim data & \cite{yang2024mattersim} & 0.278 & 2.7 \\
MACE-OMAT-0 & \texttt{medium-omat-0} & OMat24 & \cite{batatia2022mace,barrosoluque2024omat24} & 0.287 & 8.1 \\
PET-OAM-XL & \texttt{pet-oam-xl} (1.0.0) & OMat24 + sAlex + MPtrj & \cite{pozdnyakov2023pet,mazitov2025petmad} & 0.292 & 55.6 \\
MACE-MPA-0 & \texttt{medium-mpa-0} & MPtrj + sAlex & \cite{batatia2022mace,barrosoluque2024omat24} & 0.293 & 8.3 \\
MatterSim 5M & \texttt{v1.0.0-5M} & MatterSim data & \cite{yang2024mattersim} & 0.296 & 5.2 \\
Allegro-OAM-L & \texttt{allegro-oam-l} & OMat24 + sAlex + MPtrj & \cite{musaelian2023allegro,tan2026nequip} & 0.300 & 22.7 \\
SevenNet-l3i5 & \texttt{7net-l3i5} & MPtrj & \cite{park2024sevennet} & 0.302 & 21.6 \\
ORB v3 (MPA) & \texttt{orb\_v3\_conservative\_inf\_mpa} & MPtrj + Alexandria & \cite{rhodes2025orbv3} & 0.311 & 4.8 \\
ORB v3 (OMat) & \texttt{orb\_v3\_conservative\_inf\_omat} & OMat24 & \cite{rhodes2025orbv3,barrosoluque2024omat24} & 0.311 & 4.8 \\
NequIP-OAM-L & \texttt{nequip-oam-l} & OMat24 + sAlex + MPtrj & \cite{batzner2022nequip,tan2026nequip} & 0.316 & 14.2 \\
SevenNet-MF-ompa & \texttt{7net-mf-ompa} (MPA head) & MPtrj + sAlex + OMat24 & \cite{park2024sevennet,kim2025sevennetmf} & 0.316 & 81.7 \\
NequIP-OAM-XL & \texttt{nequip-oam-xl} & OMat24 + sAlex + MPtrj & \cite{batzner2022nequip,tan2026nequip} & 0.326 & 44.1 \\
DFT (OptB88vdW) & - & - & - & 0.206 & - \\
Parent crystal & - & - & - & 0.382 & - \\